\documentclass[%
 reprint,floatfix,
 amsmath,amssymb,
 aps,prd,
 superscriptaddress,
]{revtex4-2}

\usepackage{booktabs}
\usepackage{graphicx}
\usepackage{bm}
\usepackage{hyperref}
\usepackage{color}

\begin{document}

\def\tov#1{Tolman--Oppenheimer--Volkoff#1 (TOV#1)\gdef\tov{TOV}}
\def\bh#1{black hole#1 (BH#1)\gdef\bh{BH}}
\def\qnm#1{quasinormal mode#1 (QNM#1)\gdef\qnm{QNM}}
\def\uco#1{ultracompact object#1 (UCO#1)\gdef\uco{UCO}}
\def\singu#1{\emph{singustar#1}}
\newcommand{\PL}[1]{{\textcolor{red}{\sf{[PL: #1]}}}}
\newcommand{\AIfig}{Data and plotting code prepared with AI assistance; see Appendix~\ref{sec:numerics}.}

\newcommand{\paperfigure}[2][width=\linewidth]{%
  \IfFileExists{Images_paper/#2.pdf}{\includegraphics[#1]{#2.pdf}}{%
    \IfFileExists{#2.pdf}{\includegraphics[#1]{#2.pdf}}{%
      \includegraphics[#1]{#2(1).pdf}}}}

\title{Wave Scattering and Quasinormal Modes of Radially Stable Singustars}

\author{Pablo Laguna}
\affiliation{Center for Gravitational Physics, Weinberg Institute, Department of Physics, The University of Texas at Austin, Austin, TX 78712, USA}

\date{\today}

\begin{abstract}
We use singustars, polytropic shells surrounding a naked negative-mass singularity with an exactly Schwarzschild exterior, as a mathematical laboratory to investigate the intrinsic wave response of compact objects. We restrict attention to radially stable configurations without light rings. Scalar and axial gravitational waves encounter a singular endpoint at finite tortoise distance, with zero absorbed flux in both sectors. Pulse scattering shows that the surface location determines the earliest causal departure from Schwarzschild, while the surface density gradient and exterior propagation govern its amplitude. Despite perfect reflection at the singularity, the fundamental $\ell=2$ quasinormal modes decay more rapidly than their black-hole counterparts, with damping times between $39\%$ and $55\%$ of the corresponding black-hole values. Along a fixed-mass sequence approaching marginal radial stability, the quasinormal frequencies vary smoothly, exhibiting no evidence of critical behavior. At high frequencies, the overtones form a leaky-cavity spectrum whose spacing is set by the interior tortoise length and whose damping is governed by partial reflection at the outer surface. The endpoint and surface reflection phases combine to yield a common leading-order asymptotic spectrum for scalar and axial fields at fixed multipole. These results demonstrate that neither a horizon nor a light ring is necessary for quasinormal ringing.
\end{abstract}

\maketitle

\section{Introduction}
\label{sec:intro}
The prompt response and quasinormal ringing of compact objects probe different aspects of their geometry. Although the eikonal behavior of black-hole (BH) quasinormal modes (QNMs) is associated with the unstable light ring~\cite{Goebel1972,FerrariMashhoon1984,Cardoso2009}, the finite-multipole response depends on the global scattering potential and inner boundary conditions. We investigate these effects using singustars, introduced in Ref.~\cite{Laguna_singustar} (Paper I). They are solutions of the Tolman--Oppenheimer--Volkoff (TOV) equations consisting of a $\Gamma=2$ polytropic shell surrounding a naked negative-mass singularity. With an exactly Schwarzschild exterior and a singular endpoint at finite tortoise distance, they allow controlled comparisons without assuming astrophysical viability: there is no established formation mechanism, and polar stability remains unresolved.

Singustars can be radially stable or unstable~\cite{Laguna_singustar}. Here we consider only radially stable models, so that the fixed background on which the waves propagate is not itself subject to radial collapse or dispersal. This choice has a consequence for the wave problem: the compactness at which light rings first appear exceeds the largest radially stable compactness at every mass we examined (Sec.~\ref{sec:perturbations}). The radially stable models in the surveyed family therefore have neither a horizon nor light rings. They offer a setting in which to isolate the role of interior scattering and boundary conditions in producing ringing without either feature.

We first characterize and formulate scalar and axial gravitational perturbations at the singular endpoint (Sec.~\ref{sec:perturbations}). We then use pulse scattering and QNM spectra to distinguish the causal onset of interior-dependent radiation from the subsequent resonances, and to identify what sets the frequencies and damping rates of the latter (Sec.~\ref{sec:results}). We consider two sets of models: one in which the mass varies at a fixed fraction of the marginally stable compactness, and one in which the compactness varies at fixed mass. We work in units with $G=c=1$, polytropic constant $K=1$ unless displayed explicitly, and primes denoting $d/dr$.

\section{Wave propagation in singustars}
\label{sec:perturbations}

We write the static, spherically symmetric metric of a singustar as
\begin{equation}
ds^2=-e^{2\nu}dt^2+e^{2\lambda}dr^2+r^2d\Omega^2,
\label{eq:metric}
\end{equation}
with $e^{-2\lambda}=1-2\,m/r$. The metric function $\nu$, mass function $m$, pressure $p$, and total energy density $\rho$ are obtained from the TOV equations with a $\Gamma = 2$ polytropic equation of state (EOS) as in Paper I. The solution has total ADM mass $M$ and consists of a fluid shell occupying $R_o\le r\le R$, with compactness $C=M/R$. The shell contributes $m(R)-m(R_o)=M+\mu$ to the mass function. For $r\ge R$ the metric is Schwarzschild with mass $M$. For $r\le R_o$, it is negative-mass Schwarzschild with $m=-\mu$ and
$e^{2\nu}=(1+2\mu/r)/c_o$, where $c_o=(1+2\mu/R_o)e^{-2\nu(R_o)}$.
The normalization constant $c_o$ is fixed by matching the lapse at $R_o$ to the shell solution integrated with $e^{2\nu(R)}=1-2M/R$. Throughout the shell, the TOV equation for $\nu$ reads
\begin{equation}
\nu'=\frac{m+4\pi r^3p}{r(r-2m)}.
\label{eq:nuprime}
\end{equation}
Because $p$ vanishes at both surfaces, $\nu'$ is continuous across them. The density $\rho$, and with it $\nu''$, is also continuous but has a kink. Inside $R_o$, $\nu'<0$ and gravity is repulsive.

In the $(M/\sqrt{K},C)$ plane, singustars are stable in a finite region bounded by the regular-polytrope sequence and by a marginal curve $C_{\rm crit}$ that leaves the regular sequence near its maximum-mass configuration, reaches a maximum $C_{\rm crit}\simeq0.251$ at $M/\sqrt{K}\simeq0.30$, and descends to $C_{\rm crit}\to0$ at $M/\sqrt{K}\simeq0.627$. For the present work, we concentrate on stable singustar models with compactness $C = 0.9\,C_{\rm crit}$ and masses $M/\sqrt{K} = 0.2,\, 0.3,\, 0.4$, and $0.5$. To isolate the effect of compactness, we also consider a sequence at fixed mass $M/\sqrt{K}=0.3$ with $C/C_{\rm crit}=0.80$, $0.90$, $0.95$ and $0.99$, which shares its second member with the first set. The properties of the seven models are listed in Table~\ref{tab:models}. We determined $C_{\rm crit}$ in two ways, from the vanishing of the fundamental radial eigenvalue $\omega_0^2$ and from the turning-point criterion of Paper I, with the same result. All seven models have $\omega_0^2>0$.

\begin{table*}[t]
\caption{Radially stable models considered in this work ($K=1$). $C_{\rm crit}$ is the marginally stable compactness and $C_{\rm LR}$ the compactness at which a pair of light rings first appears, both at the given mass. Upper block: models at $C=0.9\,C_{\rm crit}$. Lower block: sequence at fixed mass $M=0.3$, whose $C/C_{\rm crit}=0.90$ member is repeated from the upper block. $x_R$ is the tortoise distance from the singularity to the surface and $r_*(R)$ the exterior tortoise coordinate of the surface. $\omega_0$ is the frequency of the fundamental radial mode, and $\sigma$ is the surface-gradient parameter of Eq.~(\ref{eq:sigma}). The return times $t_R$ and $t_S$ are defined in Eqs.~(\ref{eq:treturn}) and~(\ref{eq:tsing}).}
\label{tab:models}
\begin{ruledtabular}
\begin{tabular}{cccccccccccccc}
$M$ & $C_{\rm crit}$ & $C$ & $C/C_{\rm crit}$ & $C_{\rm LR}$ & $R/M$ & $R_o/M$ & $\mu/M$ & $x_R/M$ & $r_*(R)/M$ & $M\omega_0$ & $10^3\sigma$ & $t_R/M$ & $t_S/M$\\
\colrule
0.2 & 0.2334 & 0.2100 & 0.90 & 0.2988 & 4.762 & 0.283 & 0.148 & 7.760 & 5.407 & 0.0530 & 1.02 & 149.2 & 164.7\\
0.3 & 0.2507 & 0.2257 & 0.90 & 0.3175 & 4.432 & 1.016 & 0.483 & 5.868 & 4.822 & 0.0390 & 2.51 & 150.4 & 162.1\\
0.4 & 0.2384 & 0.2145 & 0.90 & 0.3243 & 4.661 & 1.855 & 0.737 & 5.120 & 5.232 & 0.0233 & 4.20 & 149.5 & 159.8\\
0.5 & 0.1991 & 0.1792 & 0.90 & 0.3275 & 5.580 & 3.193 & 0.907 & 5.169 & 6.744 & 0.0098 & 5.15 & 146.5 & 156.8\\
\colrule
0.3 & 0.2507 & 0.2006 & 0.80 & 0.3175 & 4.986 & 1.397 & 0.513 & 5.990 & 5.787 & 0.0425 & 2.17 & 148.4 & 160.4\\
0.3 & 0.2507 & 0.2257 & 0.90 & 0.3175 & 4.432 & 1.016 & 0.483 & 5.868 & 4.822 & 0.0390 & 2.51 & 150.4 & 162.1\\
0.3 & 0.2507 & 0.2382 & 0.95 & 0.3175 & 4.198 & 0.874 & 0.475 & 5.850 & 4.387 & 0.0308 & 2.67 & 151.2 & 162.9\\
0.3 & 0.2507 & 0.2482 & 0.99 & 0.3175 & 4.029 & 0.779 & 0.472 & 5.854 & 4.057 & 0.0149 & 2.79 & 151.9 & 163.6\\
\end{tabular}
\end{ruledtabular}
\end{table*}

\begin{figure}[htbp]
\centering
\paperfigure{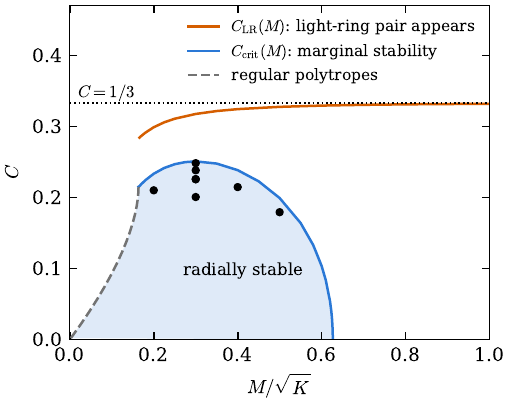}
\caption{Compactness $C_{\rm LR}(M)$ at which a pair of light rings first appears, compared with the radial marginal-stability curve $C_{\rm crit}(M)$, as functions of $M/\sqrt{K}$. The shaded region of radially stable singustars is bounded by $C_{\rm crit}$ and by the sequence of regular polytropes (dashed, up to its maximum mass). Dots: the seven models of Table~\ref{tab:models}. The horizontal reference line is $C=1/3$, at which the Schwarzschild light ring coincides with the outer surface. In the surveyed region supporting radially stable models, the light-ring threshold lies above the radial stability boundary.}
\label{fig:lightthreshold}
\end{figure}

Circular null geodesics occur at extrema of the null effective potential $e^{2\nu}/r^2$, where $r\nu'=1$. Inserting Eq.~(\ref{eq:nuprime}) gives $r=3m+4\pi r^3p$ at a light ring. For fixed mass, a pair of light rings first appears inside the shell at a compactness $C_{\rm LR}<1/3$. Figure~\ref{fig:lightthreshold} compares this threshold with the radial marginal-stability curve. For $0.17\le M/\sqrt{K}\le0.62$ we find that $C_{\rm LR}$ exceeds $C_{\rm crit}$ by at least $0.064$. As a direct check, we evaluated $r\nu'$ throughout models with $0.03\le C/C_{\rm crit}\le1$ in this mass range; its largest value is $0.55$, well below the value of unity required for a light ring. None of these radially stable models has light rings. This separation motivates our choice to restrict the wave analysis to the radially stable side of the marginal curve. For the seven models of Table~\ref{tab:models}, $e^{2\nu}/r^2$ decreases monotonically from the singularity to infinity. There is then no potential barrier or well for null geodesics, in contrast with the light-ring barrier of the BH.

We consider a minimally coupled massless test scalar field and axial gravitational perturbations of the fluid shell. For the nonzero-frequency axial wave sector considered here, the axial fluid degrees of freedom decouple; stationary axial fluid currents are not part of this wave problem~\cite{Thorne1967,Kokkotas1999}. On the other hand, polar perturbations couple to the fluid and are left for future work. Writing the scalar field as $\psi(t,r)Y_{\ell m}/r$ and the axial perturbations in Regge--Wheeler form, both master functions obey
\begin{equation}
-\partial_t^2\psi+\partial_{r_*}^2\psi-V\psi=0,
\label{eq:master}
\end{equation}
with the potential~\cite{Chandrasekhar1991,Kokkotas1999}
\begin{equation}
\begin{split} V_s=e^{2\nu}\bigg[&\frac{\ell(\ell+1)}{r^2}+\frac{2(1-s^2)m}{r^3}\\ &+4\pi(1-s)(p-\rho)\bigg],\end{split}\label{eq:V}
\end{equation}
where $s=0$ for the scalar field and $s=2$ for axial gravitational perturbations. 
The tortoise coordinate $r_*$ is obtained from $dr_*/dr=e^{\lambda-\nu}$. For $r\le R_o$, this equation integrates in closed form,
\begin{equation}
x\equiv r_*-r_*(0)=\sqrt{c_o}\left[r-2\mu\ln\left(1+\frac{r}{2\mu}\right)\right],
\label{eq:xinterior}
\end{equation}
so the singularity is at \emph{finite} tortoise distance, with $x\simeq\sqrt{c_o}\,r^2/(4\mu)$ as $r\to0$. We use $x$ as the radial coordinate in the evolutions. In the exterior, $x=r+2M\ln(r/2M-1)+b$, where the constant $b$ is fixed by continuity at $R$, and the potential (\ref{eq:V}) reduces to that of Schwarzschild.  Unlike the Schwarzschild horizon, the singular endpoint of a singustar can be reached by radial wave characteristics in finite coordinate time. 

\begin{figure}[htbp]
\centering
\paperfigure{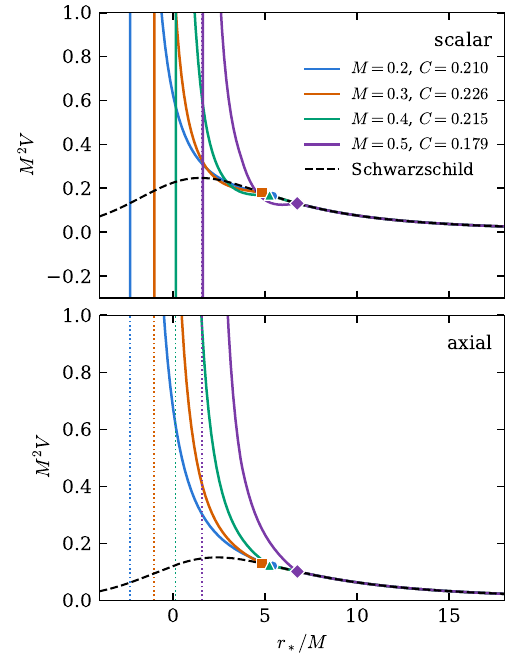}
\caption{$\ell=2$ scalar (top) and axial (bottom) potentials of the models with $C=0.9\,C_{\rm crit}$, versus the exterior tortoise coordinate $r_*=r+2M\ln(r/2M-1)$, continued inward. Symbols mark the outer surface; vertical dotted lines mark the singularity, which lies at finite $r_*$. The scalar potential turns over and falls to $-\infty$ too close to the singularity, and at values of $M^2V$ too large, to be visible on this scale. Dashed: Schwarzschild.}
\label{fig:wavepot}
\end{figure}

Figure~\ref{fig:wavepot} shows the $\ell=2$ potentials of the models with $C=0.9\,C_{\rm crit}$ as functions of the exterior tortoise coordinate. In all cases, including the fixed-mass sequence, they match Schwarzschild for $r>R$. All the surfaces lie outside the maximum of the BH potential, which is replaced by the interior. For the models shown, the axial potential increases monotonically inward, forming a wall at the singularity. The scalar potential also rises, apart from a shallow dip (at most $5\%$) just inside the surface for $M=0.4$ and $0.5$, but close to the singularity it reaches a maximum and falls to $-\infty$.

Using $x\simeq\sqrt{c_o}\,r^2/(4\mu)$, the dominant mass term in Eq.~(\ref{eq:V}) gives $V_0\simeq-1/(4x^2)$ and $V_2\simeq3/(4x^2)$. More generally, the vacuum spin-$s$ potential has the asymptotic form
\begin{equation}
V_s(x)=\frac{s^2-1}{4x^2}+O(x^{-3/2}),
\label{eq:Vsing}
\end{equation}
independent at leading order of $\ell$, $\mu$, and the shell (Appendix~\ref{sec:numerics}). The leading radial equation has power-law solutions $x^\alpha$ with $\alpha(\alpha-1)=(s^2-1)/4$, hence $\alpha=(1\pm s)/2$. For $s=0$ the repeated root produces a logarithmic branch. The two independent leading behaviors are thus
\begin{equation}
\begin{array}{ll}
\text{scalar:} & x^{1/2},\quad x^{1/2}\ln(x/x_0),\\
\text{axial:} & x^{3/2},\quad x^{-1/2},
\end{array}
\end{equation}
where $x_0$ is a reference length. Both scalar branches are square integrable with respect to $dx$, whereas the second axial branch is not, since $\int_0^\epsilon dx/x$ diverges.

In this static but non-globally hyperbolic spacetime, we define conservative wave dynamics using self-adjoint realizations~\cite{Wald1980,IshibashiWald2003}. The scalar endpoint is limit-circle and the axial endpoint is limit-point~\cite{ReedSimon2}. Since infinity is limit-point, axial perturbations admit a unique self-adjoint realization, with the admissible branch $\psi\sim x^{3/2}\propto r^3$. No additional boundary condition is required at the singularity. The scalar operator instead admits a one-parameter family of self-adjoint extensions. This distinction is inherited from negative-mass Schwarzschild~\cite{GibbonsHartnollIshibashi2005,HorowitzMarolf1995,IshibashiHosoya1999}.

For the scalar field, write the near-endpoint solution as
\begin{equation}
\psi\sim\sqrt{x}\,[A+B\ln(x/x_0)].
\label{eq:scalarbranches}
\end{equation}
Since $x\propto r^2$, the physical field $\Phi=\psi Y_{\ell m}/r$ is finite for $B=0$ but diverges logarithmically otherwise. The radial gradient contribution to the ordinary scalar-field Killing energy is proportional to
\begin{equation}
E_{\rm grad}\propto\int_0^\epsilon e^{\nu-\lambda}r^2
\left|\partial_r(\psi/r)\right|^2dr.
\end{equation}
Near the core, $e^{\nu-\lambda}\propto r^{-1}$. The logarithmic branch therefore gives a divergent integral $\int_0^\epsilon dr/r$. Requiring finite ordinary scalar-field energy selects $B=0$, the Friedrichs extension, which we adopt below. Its Killing energy is nonnegative because the static Killing vector is everywhere timelike. Other extensions need not have this positivity.

Self-adjointness alone does not imply stability: the spatial operator must also be nonnegative. For axial perturbations with $\ell\ge2$, the horizonless condition $2m/r<1$ and the EOS inequality $\rho\ge p$ imply
\begin{equation}
V_{\rm ax}>e^{2\nu}\frac{\ell(\ell+1)-3}{r^2}>0.
\end{equation}
The axial operator is consequently nonnegative. Both the axial and Friedrichs scalar evolutions are stable on the fixed background; this does not establish radial or polar stability of the fluid configuration.

For a monochromatic solution $\psi=e^{-i\omega t}u(x)$ with real $\omega$, the real potential implies conservation of the radial current
\begin{equation}
\mathcal J=\frac{1}{2i}\left(u^*\partial_x u-u\partial_x u^*\right).
\end{equation}
For the scalar solution in Eq.~(\ref{eq:scalarbranches}), $\mathcal J(0)={\rm Im}(A^*B)$. A self-adjoint boundary condition imposes a real linear relation between $A$ and $B$, so $\mathcal J(0)=0$. In particular, the Friedrichs choice sets $B=0$. The unique admissible axial branch likewise has zero endpoint current.

At infinity, $u\sim A_{\rm in}e^{-i\omega x}+A_{\rm out}e^{i\omega x}$. Conservation of $\mathcal J$ gives
\begin{equation}
\mathcal J=\omega\left(|A_{\rm out}|^2-|A_{\rm in}|^2\right)=0,
\end{equation}
and hence, for real nonzero scattering frequencies,
\begin{equation}
|\mathcal R(\omega)|^2=1,\qquad
\mathcal R=\frac{A_{\rm out}}{A_{\rm in}}.
\end{equation}
The singularity is thus perfectly reflecting, in the sense of zero absorbed flux, even for the attractive scalar potential. This does not preclude temporary trapping or frequency-dependent scattering phases. Unlike a BH horizon, the inner endpoint provides no absorptive channel in these self-adjoint scattering problems.

\section{Intrinsic response of a singustar}
\label{sec:results}

\subsection{Causal emergence of interior-dependent radiation}

We examine the intrinsic response by evolving time-symmetric $\ell=2$ scalar and axial perturbations, initially Gaussian pulses of standard deviation $2M$ centered at $r_*=40M$. The waveforms are extracted at $r_*=120M$, using the same exterior tortoise coordinate for all backgrounds. The numerical implementation is described in Appendix~\ref{sec:numerics}.

\begin{figure*}[htbp]
\centering
\paperfigure[width=0.9\textwidth]{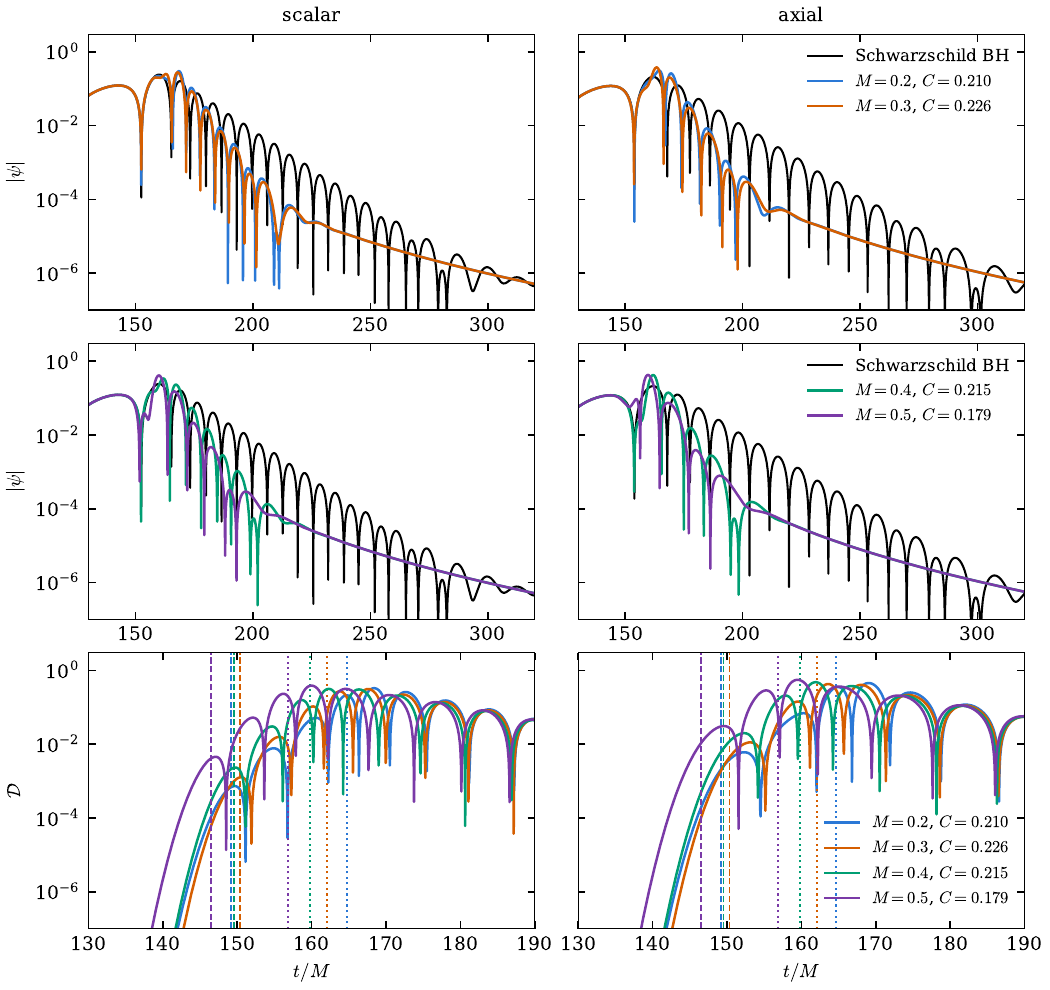}
\caption{Pulse scattering, $\ell=2$, for the radially stable singustars with $C=0.9\,C_{\rm crit}$ (upper block of Table~\ref{tab:models}), observed at $r_*=120M$ for a Gaussian of width $2M$ released at $r_*=40M$. Top and middle: $|\psi|$, with the Schwarzschild BH in black. The direct (outgoing) half of the pulse passes the observer at $t\simeq80M$, outside the range shown. Bottom: normalized departure from the BH signal, Eq.~(\ref{eq:departure}), around its onset ($130\leq t/M\leq190$). Vertical lines mark the return times from the outer surface, $t_R$ (dashed), and from the singularity, $t_S$ (dotted), of the model of the same color, Eqs.~(\ref{eq:treturn}) and~(\ref{eq:tsing}).}
\label{fig:waveforms}
\end{figure*}

Figure~\ref{fig:waveforms} shows the waveforms of the four models with $C=0.9\,C_{\rm crit}$; the fixed-mass sequence is discussed in Sec.~\ref{sec:sequence}. The upper two rows characterize the intrinsic response of each spacetime: the prompt signal, the QNM ringing and its damping, and the late-time tail. The bottom row identifies when radiation that depends on the interior first reaches the observer. It shows the normalized difference
\begin{equation}
\mathcal{D}(t)=\frac{|\psi_{\rm SS}(t)-\psi_{\rm BH}(t)|}{\max_{t'}|\psi_{\rm BH}(t')|},
\label{eq:departure}
\end{equation}
where $\psi_{\rm SS}$ and $\psi_{\rm BH}$ are the singustar and BH waveforms, computed with the same pulse, extraction radius, and exterior tortoise coordinate, and with no relative alignment in time or amplitude. The maximum is taken separately for the scalar and axial fields. In both it is the direct outgoing pulse, which passes the observer at $t\simeq80M$.

Since the exterior is exactly Schwarzschild, causality requires identical waveforms for identical compact-support exterior initial data until information from the interior can reach the observer. For a pulse centered at $r_*=40M$, the geometrical return time from the outer surface is
\begin{equation}
t_R=160M-2r_*(R),
\label{eq:treturn}
\end{equation}
and the return time from the singularity is
\begin{equation}
t_S=t_R+2x_R,
\label{eq:tsing}
\end{equation}
where $x_R=x(R)$ (Table~\ref{tab:models}). These times refer to characteristics starting at the pulse center. For initial data supported within $|r_*-40M|<8M$, the earliest possible return from the outer surface is $t_R-8M$, and no signal carrying information about the singular endpoint can reach the observer before $t_S-8M$. In additional evolutions with such compact-support data, the difference before $t_R-8M$ is consistent with truncation error, at most $2.0\times10^{-8}$ at $h=0.01M$ and $5.1\times10^{-9}$ at $h=0.005M$, thus converging at second order. This verifies the causal origin of the early agreement.

For the Gaussian pulse, which has no sharp front, both $t_R$ and $t_S$ are geometrical reference times rather than strict causal onsets. The leading edge reaches $\mathcal{D}=10^{-4}$ between $2.8M$ and $4.4M$ before $t_R$. The return times of the four models differ by less than $4M$, and the $M=0.5$ model, which has the largest $R/M$ and hence the smallest $t_R$, departs first. More than $12M$ before $t_R$ (and after the direct pulse has passed), the difference is $\lesssim6\times10^{-9}$ at $h=0.01M$ and decreases as $h^2$. The largest amplitude after the direct pulse is reached between $0.2M$ before and $5.9M$ after $t_S$, when the part of the pulse that crosses the shell returns from the singularity. It exceeds that of the BH by up to a factor of about $2$, consistent with the absence of absorption at the singularity.

\subsection{Imprint of the surface density gradient}
\label{sec:gradient}
The amplitude of the early departure is set, to leading order, by the matter just inside the surface. Writing the EOS as $p=K\rho_0^2$ and $\rho=\rho_0+p$, hydrostatic equilibrium gives $2K\rho_0'=-(1+2K\rho_0)\nu'$ inside the shell. With $y=r/M$ and $\bar\rho=M^2\rho$, the one-sided density gradient at the surface is
\begin{equation}
\left.\frac{d\bar\rho}{dy}\right|_{R^-}=-\frac{M^2}{K}\frac{C^2}{2(1-2C)}.
\label{eq:surfacegradient}
\end{equation}
Since the metric and its first derivatives match the exterior at $R$, the leading difference between the interior potential and the formal continuation of the Schwarzschild potential is the density term in Eq.~(\ref{eq:V}). Using $R-r\simeq(1-2C)(x_R-x)$ just inside the surface,
\begin{equation}
\begin{split}M^2(V-V^{\rm BH})={}&-2\pi(1-s)\,\sigma\,\frac{x_R-x}{M}\\ &+O\!\left(\frac{(x_R-x)^2}{M^2}\right),\end{split}
\label{eq:surfacepotential}
\end{equation}
where
\begin{equation}
\sigma\equiv\frac{M^2}{K}\,C^2(1-2C).
\label{eq:sigma}
\end{equation}
The potential is thus continuous at the surface but its slope is not. The leading correction is opposite in sign for the scalar and axial sectors, as are the observed signs of $\psi_{\rm SS}-\psi_{\rm BH}$ at early times. In the first-order scattering regime, one therefore expects $\mathcal{D}\propto\sigma$ at a fixed time relative to $t_R$, when the effects of exterior propagation can be held fixed. The fixed-mass sequence in Sec.~\ref{sec:sequence} provides a separate test of these effects.

The four models with $C=0.9\,C_{\rm crit}$ test this scaling, since $\sigma$ increases by a factor of $5.0$ from $M=0.2$ to $M=0.5$, mostly through $M^2/K$. Between $t_R-6M$ and $t_R-3M$, the ratio $\mathcal{D}/\sigma$ varies among the models by at most $27\%$ for the scalar field and $12\%$ for the axial field. The residual variation is expected, because the pulse is also scattered by the exterior potential, which depends on $R/M$. The time at which $\mathcal{D}$ reaches a fixed threshold therefore depends on $\sigma$ as well as on $t_R$. The $M=0.2$ and $M=0.4$ models have nearly the same return time, $149.2M$ and $149.5M$, but $\mathcal{D}=10^{-2}$ is reached at $157.6M$ (scalar) and $155.7M$ (axial) for the former, compared with $152.5M$ and $150.0M$ for the latter, whose surface gradient is four times larger.

\subsection{Quasinormal modes}

\begin{figure}[htbp]
\centering
\paperfigure{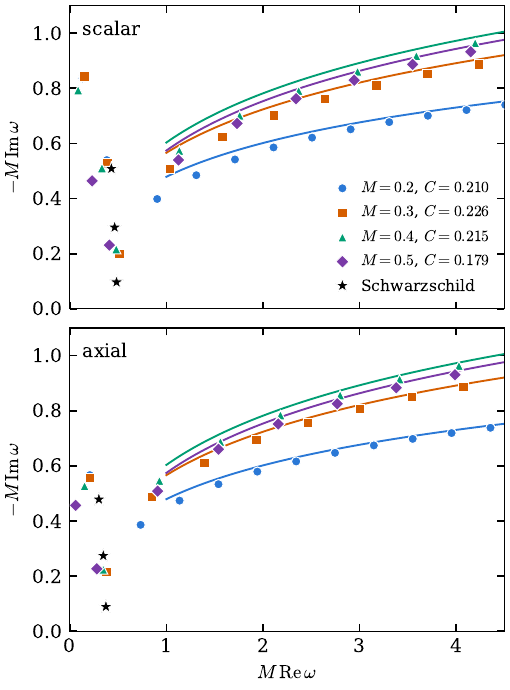}
\caption{$\ell=2$ QNM spectra of the models with $C=0.9\,C_{\rm crit}$, for the scalar (top) and axial (bottom) fields. Stars: first three Schwarzschild QNMs. The curves are not fits: they show the cavity estimate, Eq.~(\ref{eq:kinkdamping}), evaluated with the $x_R$ and $\sigma$ of each model.}
\label{fig:spectrum}
\end{figure}

The intrinsic resonances are the zeros of the Wronskian $\mathcal W(\omega)$ of the inner-admissible and outgoing radial solutions. We integrate $\psi_{\rm in}$ outward from a series at $r\to0$, and the outgoing solution inward from its asymptotic series along a ray in the complex $r$ plane, on which it is the stable solution. The zeros of $\mathcal W$ are refined by a secant iteration and their number is verified with the argument principle; Schwarzschild QNMs come from a continued fraction. Table~\ref{tab:qnm} lists the least-damped modes and Fig.~\ref{fig:spectrum} shows the spectrum.

\begin{table*}[t]
\caption{Fundamental mode and first two overtones, $M\omega$, of the $\ell=2$ scalar (Friedrichs) and axial fields of the radially stable models of Table~\ref{tab:models}, ordered by damping rate. The lower block is the fixed-mass sequence. The Schwarzschild reference has no material surface.}
\label{tab:qnm}
\footnotesize
\begin{ruledtabular}
\begin{tabular}{cccccccc}
 & & \multicolumn{3}{c}{scalar} & \multicolumn{3}{c}{axial}\\
$M$ & $C$ & $n=0$ & $n=1$ & $n=2$ & $n=0$ & $n=1$ & $n=2$\\
\colrule
\multicolumn{2}{c}{Schwarzschild} & $0.4836-0.0968i$ & $0.4639-0.2956i$ & $0.4305-0.5086i$ & $0.3737-0.0890i$ & $0.3467-0.2739i$ & $0.3011-0.4783i$\\
0.2 & 0.210 & $0.5248-0.1993i$ & $0.9045-0.3986i$ & $1.3098-0.4848i$ & $0.3961-0.2153i$ & $0.7331-0.3859i$ & $1.1365-0.4738i$\\
0.3 & 0.226 & $0.5141-0.1997i$ & $1.0388-0.5070i$ & $0.3889-0.5271i$ & $0.3807-0.2151i$ & $0.8478-0.4872i$ & $0.2097-0.5564i$\\
0.4 & 0.215 & $0.4806-0.2165i$ & $0.3327-0.5106i$ & $1.1346-0.5740i$ & $0.3445-0.2245i$ & $0.1524-0.5268i$ & $0.9282-0.5459i$\\
0.5 & 0.179 & $0.4102-0.2311i$ & $0.2309-0.4641i$ & $1.1249-0.5401i$ & $0.2799-0.2267i$ & $0.0601-0.4569i$ & $0.9099-0.5084i$\\
\colrule
0.3 & 0.201 & $0.4772-0.2208i$ & $1.0190-0.5110i$ & $0.3181-0.5115i$ & $0.3437-0.2272i$ & $0.8292-0.4887i$ & $0.1413-0.5243i$\\
0.3 & 0.226 & $0.5141-0.1997i$ & $1.0388-0.5070i$ & $0.3889-0.5271i$ & $0.3807-0.2151i$ & $0.8478-0.4872i$ & $0.2097-0.5564i$\\
0.3 & 0.238 & $0.5290-0.1864i$ & $1.0404-0.4999i$ & $0.4252-0.5291i$ & $0.3971-0.2062i$ & $0.8507-0.4814i$ & $0.2464-0.5672i$\\
0.3 & 0.248 & $0.5390-0.1746i$ & $1.0377-0.4922i$ & $0.4545-0.5278i$ & $0.4090-0.1978i$ & $0.8499-0.4748i$ & $0.2767-0.5732i$\\
\end{tabular}
\end{ruledtabular}
\end{table*}

In every model and in both sectors, the fundamental mode is more strongly damped than its BH counterpart. For $C=0.9\,C_{\rm crit}$, the damping times $\tau=1/|\operatorname{Im}\omega|$ are $5.0M$, $5.0M$, $4.6M$ and $4.3M$ for the scalar field, in order of increasing mass, compared with $10.3M$ for the BH, and $4.6M$, $4.6M$, $4.5M$ and $4.4M$ for the axial field, compared with $11.2M$. Perfect reflection at the singularity therefore does not imply long-lived ringing. With no light-ring barrier outside, radiation returned by the singularity leaks out through the surface. The oscillation frequency decreases with increasing mass along this set, and its values bracket the BH value in both sectors.

These values are confirmed by the evolutions. Because the ringing is short, a single damped sinusoid is not an adequate description of the waveforms. We fit the $h=0.005M$ waveforms from $t=185M$ to $265M$ with the fundamental mode, whose complex frequency is free, the next two modes of Table~\ref{tab:qnm} with fixed frequencies, and the inverse-power series $\sum_{j=5}^{10}c_j\,[(t-120M)/M]^{-j}$ for the tail. The powers are an effective representation of the tail at these intermediate times and are not meant to identify its asymptotic exponent. For all seven models and both fields, the fitted fundamental frequencies agree with the unrounded frequency-domain results to a relative accuracy of $7\times10^{-6}$ or better. Moving the start of the fit between $180M$ and $190M$, or its end between $245M$ and $285M$, changes the fitted $\omega$ by at most $1.3\times10^{-5}$ in relative terms. Extending the tail series to $j=11$ or $12$ changes it by at most $8\times10^{-6}$, whereas truncating it at $j=9$ or $8$ changes it by up to $7\times10^{-5}$ and $5\times10^{-4}$, respectively. The tail truncation is thus the main source of uncertainty in the fit. Further details of the fit, the waveform resolution study and the Schwarzschild reference fit are given in Appendix~\ref{sec:numerics}.

The high-frequency modes form a regular sequence that can be understood quantitatively. They are the analogs of the $w$-modes of relativistic stars~\cite{Kokkotas1999}. For regular polytropes, the high-frequency spacing and the logarithmic growth of the damping caused by the discontinuity at the stellar surface were derived in Ref.~\cite{Zhang2011}. Here the regular center is replaced by the singular endpoint. The shell and the core act as a leaky cavity of tortoise length $x_R$, bounded by the perfectly reflecting singularity and by the partially reflecting outer surface, where the slope of the potential is discontinuous. If $\mathcal R_{\rm eff}$ is the amplitude retention factor per round trip of duration $T_{\rm rt}$, then
\begin{equation}
|\operatorname{Im}\omega|\simeq-\frac{\ln|\mathcal R_{\rm eff}|}{T_{\rm rt}},\qquad T_{\rm rt}\simeq2x_R,
\label{eq:cavitydamping}
\end{equation}
and consecutive modes are separated by $\Delta\operatorname{Re}\omega\simeq\pi/x_R$. At high frequency, a jump $\Delta(\partial_x V)$ in the tortoise-coordinate slope of the potential reflects an amplitude of magnitude $|\Delta(\partial_x V)|/(8|\omega|^3)$~\cite{Berry1982}. With Eq.~(\ref{eq:surfacepotential}) this gives $|\mathcal R_{\rm eff}|\simeq\pi\sigma/(4|M\omega|^3)$ for both $s=0$ and $s=2$, and
\begin{equation}
|\operatorname{Im}\omega|\simeq\frac{1}{2x_R}\ln\frac{4|M\omega|^3}{\pi\sigma}.
\label{eq:kinkdamping}
\end{equation}
The reflection factor coincides with that of Ref.~\cite{Zhang2011} for polytropic index $N=1$, since it depends only on the structure of the outer surface.

Both the inner fluid boundary at $x_o=x(R_o)$ and the outer surface have density-gradient discontinuities and can scatter waves. To leading order in their high-frequency reflection coefficients, their contributions to the resonance condition carry propagation factors $e^{2i\omega x_o}$ and $e^{2i\omega x_R}$, respectively, up to the common endpoint reflection phase. Writing $\omega=\omega_{\rm R}-i\gamma$ with $\gamma>0$, the magnitude of the inner contribution relative to the outer one therefore contains the suppression factor $e^{-2\gamma(x_R-x_o)}$, in addition to the ratio of the local slope jumps. Along the asymptotic sequence, where $\gamma$ grows logarithmically, this favors the outermost interface for any fixed nonzero shell thickness. For the first mode with $M\operatorname{Re}\omega>3$, the estimated inner contribution, including the ratio of slope jumps, is at most $0.8\%$ of the outer one in all seven models. Equation~(\ref{eq:kinkdamping}) is thus an outer-interface, high-frequency approximation, not a neglect of the inner discontinuity in the numerical wave equation. Its accuracy at finite frequency is tested directly against the full potentials, which include both interfaces.

Neither the spacing nor the outer-interface damping estimate has free parameters. For $M\operatorname{Re}\omega>3$, the computed spacings agree with $\pi/x_R$ to $1.5\%$ and the damping rates with Eq.~(\ref{eq:kinkdamping}) to $3\%$ (Fig.~\ref{fig:spectrum}). The damping grows only logarithmically with frequency, as expected for reflection from a discontinuity in a derivative of the potential. The $M=0.2$ model, with the largest $x_R$, has the most closely spaced and least-damped overtones, even though its surface reflects the least.

The estimate does not apply to the fundamental modes, whose wavelength is comparable to the scale on which the whole potential varies: there, Eq.~(\ref{eq:kinkdamping}) overestimates the damping rate by between $4\%$ and $116\%$, depending on the model and the sector. The same discontinuity that sets the amplitude of the early departure $\mathcal D$ thus controls the damping of the overtones, but not that of the fundamental mode.

The singular endpoint fixes the reflection phase but not the leading damping. In the high-frequency limit at fixed $\ell$, the inverse-square potential $(s^2-1)/(4x^2)$ gives the admissible solution $\sqrt{x}\,J_{s/2}(\omega x)$, proportional to $\cos[\omega x-(s+1)\pi/4]$ for $|\omega|x\gg1$. With the convention $e^{-i\omega t}$, the endpoint reflection factor is $e^{-i(s+1)\pi/2}$, whereas the leading outer-surface reflection coefficient (excluding propagation) is $-i\pi(1-s)\sigma/[4(M\omega)^3]$. Their product is the same for $s=0$ and $s=2$, yielding
\begin{equation}
-\frac{\pi\sigma}{4(M\omega)^3}\,e^{2i\omega x_R}=1
\label{eq:quantization}
\end{equation}
for both fields. Its modulus gives Eq.~(\ref{eq:kinkdamping}), and its solutions $\omega_L$ are independent of $\ell$ and $s$. In contrast, at a regular stellar center the centrifugal barrier fixes an $\ell$-dependent phase~\cite{Zhang2011}. Here the angular term enters at subleading order through $w_0x^{-3/2}$ in Eq.~(\ref{eq:Wexp}). For positive real frequency, first-order perturbation of the Bessel solution yields the phase shift $-\pi I_sw_0/(2\sqrt{\omega})$: the integral follows by rescaling $z=\omega x$. The resulting real frequency offset $\Delta\operatorname{Re}\omega=\delta\,\pi/x_R$ is, to leading order in $|\operatorname{Im}\omega_L|/\operatorname{Re}\omega_L$,
\begin{equation}
\delta\simeq\frac{I_s\,w_0}{2\sqrt{\operatorname{Re}\omega_L}},\qquad
I_s=\int_0^\infty\frac{J_{s/2}^2(z)}{\sqrt z}\,dz,
\label{eq:phaseshift}
\end{equation}
where $I_0=3I_2\simeq2.469$. Replacing $\operatorname{Re}\omega_L$ by $\operatorname{Re}\omega$ changes the estimate only at higher order. The expansion assumes fixed $\ell$, not the eikonal limit $\ell\to\infty$.

\begin{figure}[htbp]
\centering
\paperfigure{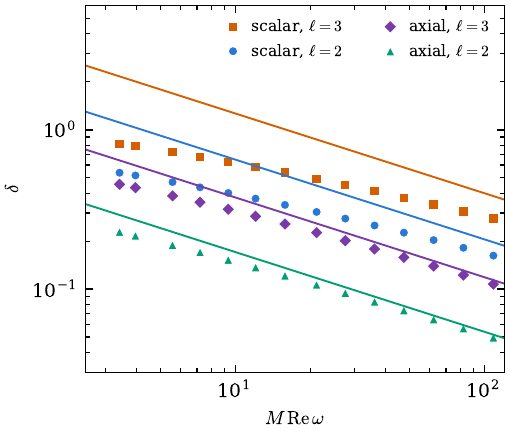}
\caption{Offset $\delta=(x_R/\pi)\operatorname{Re}(\omega-\omega_L)$ of the computed QNM frequencies of the $M=0.3$, $C=0.9\,C_{\rm crit}$ model from the solutions $\omega_L$ of Eq.~(\ref{eq:quantization}), in units of the mode spacing. Symbols: a selection of the computed modes. Lines: first-order prediction, Eq.~(\ref{eq:phaseshift}), without free parameters.}
\label{fig:phase}
\end{figure}

We followed the $\ell=2$ and $\ell=3$ modes of the $M=0.3$ and $M=0.5$ models with $C=0.9\,C_{\rm crit}$ up to $M\operatorname{Re}\omega\simeq110$; Fig.~\ref{fig:phase} shows the former model. For $M\operatorname{Re}\omega>10$, the absolute difference $|M\operatorname{Im}(\omega-\omega_L)|$ is at most $0.004$. The offset $\delta$ decreases with frequency and approaches Eq.~(\ref{eq:phaseshift}): at the highest frequencies it has reached $94\%$--$96\%$ of the predicted value for the axial field and $72\%$--$85\%$ for the scalar field, for which $w_0I_s$ is larger and higher-order corrections are more important. For fixed multipoles, the scalar and axial spectra approach a common sequence, with leading real-frequency offsets scaling as $(\operatorname{Re}\omega_L)^{-1/2}$. At the frequencies of Fig.~\ref{fig:spectrum} the offsets are still a sizable fraction of the mode spacing.

During the QNM-dominated phase, $\mathcal{D}$ provides little additional information. Since the singustar modes decay faster in all the models, $|\psi_{\rm SS}-\psi_{\rm BH}|\simeq|\psi_{\rm BH}|$, and the curves in the bottom row of Fig.~\ref{fig:waveforms} converge to the BH ringdown. The rapid damping also exposes the tail early: it dominates the singustar waveforms after $t\simeq220M$, whereas the BH is still ringing at $t\simeq290M$.

At late times, the common asymptotic Schwarzschild curvature leads to the same expected power-law decay exponent~\cite{Price1972}. For time-symmetric initial data at fixed radius (toward timelike infinity), the expected decay is $t^{-(2\ell+4)}=t^{-8}$ for $\ell=2$. In longer runs at $r_*=20M$, performed in extended precision to avoid roundoff, the local exponent at $t=600M$ is $-8.06$ for the BH and for the four singustars, in both sectors, and it approaches $-8$ with time. The tail amplitudes at this time agree with that of the BH to $5\times10^{-4}$ for these initial data, but their equality is not implied by the common asymptotic geometry alone.

\subsection{Dependence on compactness at fixed mass}
\label{sec:sequence}

In the set with $C=0.9\,C_{\rm crit}$, the mass, compactness and interior length all vary. The sequence at $M=0.3$ (lower block of Table~\ref{tab:models}) keeps the mass fixed and varies the compactness. As $C/C_{\rm crit}$ increases from $0.80$ to $0.99$, the surface moves inward from $R=4.99M$ to $4.03M$, the inner shell boundary from $R_o=1.40M$ to $0.78M$, and $\sigma$ increases by $29\%$. Despite this substantial change in shell geometry, $x_R$ varies by less than $2.4\%$. Thus the interior travel time is nearly constant, making this sequence particularly useful for distinguishing changes in the scattering potential from changes in the cavity length.

\begin{figure*}[htbp]
\centering
\paperfigure[width=0.9\textwidth]{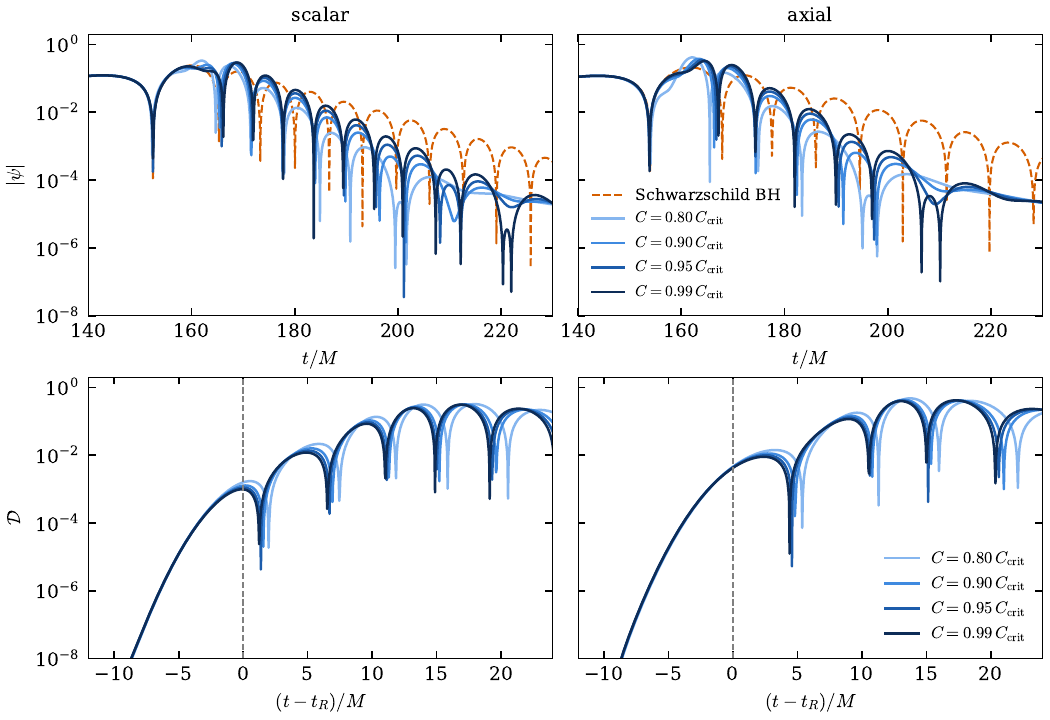}
\caption{Pulse scattering, $\ell=2$, along the fixed-mass sequence $M=0.3$, with the same initial data and observer as in Fig.~\ref{fig:waveforms}. Top: $|\psi|$, with the Schwarzschild BH dashed. Bottom: normalized departure from the BH signal, Eq.~(\ref{eq:departure}), versus time measured from the return time $t_R$ of each model.}
\label{fig:waveformsM03}
\end{figure*}

Figure~\ref{fig:waveformsM03} shows the waveforms. The surface enters the early signal mainly through the return time, which increases from $148.4M$ to $151.9M$. Measured from $t_R$, the leading edges nearly coincide: $\mathcal{D}=10^{-4}$ is reached $3.4M$--$3.5M$ (scalar) and $3.8M$--$3.9M$ (axial) before $t_R$ in all four models. Between $t_R-6M$ and $t_R-3M$, $\mathcal{D}$ differs from its value at $C=0.80\,C_{\rm crit}$ by at most $7\%$ (scalar) and $13\%$ (axial), less than the $29\%$ expected from $\sigma$ alone. Exterior propagation accounts for much of the difference. For real positive frequencies large compared with the local potential scale, the exterior wavenumber is $k=(\omega^2-V^{\rm BH})^{1/2}\simeq\omega-V^{\rm BH}/(2\omega)$. Relative to free propagation along the two legs of the path, the leading correction is therefore the phase factor $e^{-iJ/\omega}$, where
\begin{equation}
J=\frac12\left(
\int_{r_*(R)}^{40M} V^{\rm BH}\,dr_*+
\int_{r_*(R)}^{120M} V^{\rm BH}\,dr_*
\right).
\label{eq:Jphase}
\end{equation}
In the first-order scattering estimate, this factor corrects the phase of the surface-reflected Fourier components before reconstructing the time-domain difference in Eq.~(\ref{eq:departure}). The correction is dispersive: its group delay relative to free propagation is $J/\omega^2$. Along the sequence $MJ$ increases from $1.13$ to $1.44$ (scalar) and from $0.97$ to $1.19$ (axial), which offsets much of the increase in $\sigma$ in the early time-domain signal. Including this phase correction reproduces the relative variation of $\mathcal{D}$ to within $8\%$. Thus, for the configurations studied, the factor-of-five variation in $\sigma$ in Sec.~\ref{sec:gradient} is driven predominantly by $M^2/K$, whereas the more modest variation of $\sigma$ at fixed mass is largely compensated by exterior propagation.

\begin{figure}[htbp]
\centering
\paperfigure{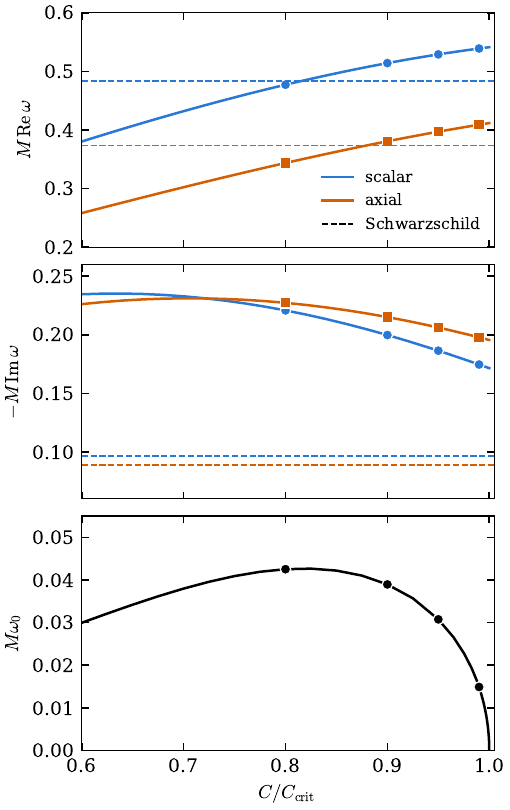}
\caption{Fundamental $\ell=2$ QNM along the sequence $M=0.3$: oscillation frequency (top) and damping rate (middle) of the scalar and axial fields. Dashed lines: Schwarzschild. Bottom: frequency of the fundamental radial mode, which vanishes at $C=C_{\rm crit}$. Symbols mark the models of Table~\ref{tab:models}.}
\label{fig:modesC}
\end{figure}

The fundamental modes respond more strongly (Fig.~\ref{fig:modesC}). From $C/C_{\rm crit}=0.80$ to $0.99$, the oscillation frequency increases by $13\%$ (scalar) and $19\%$ (axial), crossing the BH value in both sectors, and the damping rate decreases by $21\%$ and $13\%$. The damping times increase from $4.5M$ to $5.7M$ (scalar) and from $4.4M$ to $5.1M$ (axial). Since $x_R$ is nearly constant (and decreases slightly overall), the longer lifetime cannot be explained by an increase in the cavity travel time. A plausible interpretation is that, as the surface moves inward, more of the BH potential on the outer side of its maximum is retained, enhancing reflection of the low-frequency waves. Changes in the interior potential can also contribute; unlike the high-frequency overtones, the fundamental modes probe the full scattering potential. Even at $0.99\,C_{\rm crit}$ the damping rates remain $1.8$ (scalar) and $2.2$ (axial) times the BH values.

The high-frequency modes, in contrast, are nearly insensitive to compactness. For $M\operatorname{Re}\omega\simeq3$ their damping rates vary by about $1\%$ along the sequence. This agrees with Eq.~(\ref{eq:kinkdamping}), in which $\sigma$ enters only logarithmically and its increase is largely compensated by the small decrease of $x_R$. For $M\operatorname{Re}\omega>3$, the spacing $\pi/x_R$ and the damping estimate hold with the same accuracy as before, $1.5\%$ and about $3\%$, respectively.

Finally, the approach to marginal radial stability produces no evidence of critical behavior in the scalar and axial wave response over the range sampled. The fundamental radial eigenvalue $\omega_0^2$ approaches zero at $C_{\rm crit}$, whereas the scalar and axial QNMs vary smoothly through $C=0.99\,C_{\rm crit}$ (Fig.~\ref{fig:modesC}). This distinction is expected on a fixed spherical background: at linear order these fields do not couple to the radial oscillations of the fluid. The results thus indicate that scalar and axial ringing need not exhibit a distinct signature of proximity to the radial stability threshold; they do not establish the behavior arbitrarily close to or across it. The late-time tail amplitudes at $t=600M$ also agree with that of the BH to $2\times10^{-4}$ for these initial data.

\section{Discussion and conclusions}
\label{sec:discussion}
The singustar family provides a controlled mathematical setting in which to distinguish causal accessibility from intrinsic resonances. The scalar and axial wave operators have different endpoint classifications, but the adopted dynamics in both sectors are nonnegative and perfectly reflecting. Compact-support pulse experiments verify that the earliest departure from Schwarzschild is set by the surface, while the leading potential correction explains the dependence of the early signal on the density gradient there.

Restricting the analysis to the radially stable part of the surveyed family removes light rings from the problem (Fig.~\ref{fig:lightthreshold}). The damping rates of the fundamental $\ell=2$ modes of the seven models are then between $1.8$ and $2.6$ times those of the BH, although the singularity absorbs nothing. At high frequencies, the overtones are those of a leaky cavity between the singularity and the outer surface. Their spacing measures the tortoise extent of the interior, and their damping is governed by the surface density gradient to leading order, as for the $w$-modes of regular polytropes~\cite{Zhang2011}. The singular endpoint contributes a multipole-independent reflection phase whose spin dependence cancels that of the outer-surface reflection, yielding a common leading-order spectrum for fixed multipoles in the scalar and axial sectors.

The physical mechanism underlying these resonances differs from that of a Schwarzschild BH. In the BH case, quasinormal ringing is associated with scattering by the curvature potential barrier, with radiation escaping both through the horizon and toward infinity. In the eikonal limit, this mechanism is closely related to the unstable light ring~\cite{Goebel1972,FerrariMashhoon1984,Cardoso2009}. The singustars considered here exhibit quasinormal ringing in the absence of either a horizon or a light-ring barrier. At high frequencies and fixed multipole, their resonances arise from repeated propagation between the perfectly reflecting singular endpoint and the partially reflecting outer surface, while their fundamental modes probe the full scattering potential. Remarkably, despite the absence of an absorptive inner boundary, their fundamental modes decay faster than their BH counterparts. These results illustrate that neither a light ring nor an absorptive boundary is necessary for quasinormal ringing, and that perfect reflection at an inner boundary does not guarantee long-lived resonances. Since the radially stable models studied here have no light rings, they cannot be used to test the association between light rings and the early non-QNM part of the ringdown reported in Ref.~\cite{Dyer2026}.

The sequence at fixed mass provides a complementary test of the different physical scales governing the wave response. With $x_R$ nearly constant, increasing the compactness toward marginal stability shifts the return time, raises the scalar and axial fundamental frequencies and lengthens their damping times, but leaves the high-frequency overtones and the amplitude of the early departure nearly unchanged. The latter is controlled by the surface density gradient and dispersive propagation through the exterior. The absence of critical behavior in the sampled scalar and axial QNMs, even close to the radial stability boundary, illustrates the distinction between these wave resonances and the radial fluid mode.

These results concern an idealized mathematical laboratory, not an astrophysical population of compact objects. The models are radially stable, with fundamental radial periods $2\pi/\omega_0$ of $119M$, $161M$, $270M$ and $639M$ for the models with $C=0.9\,C_{\rm crit}$ and $M=0.2$, $0.3$, $0.4$ and $0.5$, respectively. Along the fixed-mass sequence, the period grows from $148M$ at $0.80\,C_{\rm crit}$ to $422M$ at $0.99\,C_{\rm crit}$. These are much longer than the QNM damping times, and radial perturbations of the shell do not grow. The fixed-background approximation is therefore not limited by radial collapse or dispersal, but the polar stability of the models remains open. Negative-mass Schwarzschild has growing polar modes~\cite{GibbonsHartnollIshibashi2005,GleiserDotti2006,CardosoCavaglia2006,DottiGleiser2009}; deciding whether singustars inherit them requires the coupled polar fluid problem. Our seven models sample one curve of constant $C/C_{\rm crit}$ and one line of constant mass, so the numerical findings should not be interpreted as universal bounds on QNM damping throughout the stable region. A separate companion study (in preparation) examines how source motion can produce additional radiation distinct from these intrinsic resonances.

\begin{acknowledgments}
This work is supported by NSF grants PHY-2411068 and PHY-2207780. The author used Claude (Anthropic; Claude Opus 5.6) to assist in drafting and revising parts of the manuscript text, in checking derivations, and in the numerical implementation. ChatGPT (OpenAI) assisted with the restructuring and editorial revisions. The author directed this work, reviewed and verified all content, for which he takes full responsibility.
\end{acknowledgments}

\appendix

\section{Numerical implementation and validation}
\label{sec:numerics}

For $r\le R_o$, $e^{2\nu}(1-2m/r)=(1+2\mu/r)^2/c_o$, so $dr_*/dr=\sqrt{c_o}\,r/(r+2\mu)$, which integrates to Eq.~(\ref{eq:xinterior}). Expanding, $x=\sqrt{c_o}\,[r^2/(4\mu)-r^3/(12\mu^2)+\dots]$, so $r^2=4\mu x/\sqrt{c_o}+O(x^{3/2})$. Substituting in the spin-$s$ potential $e^{2\nu}[\ell(\ell+1)/r^2+(1-s^2)2m/r^3]$ with $m=-\mu$, and keeping the $r^3$ correction to $x$ in the leading term,
\begin{equation}
W=\frac{w_0}{x^{3/2}}+O(x^{-1}),\qquad w_0=\frac{\ell(\ell+1)+\frac13(1-s^2)}{4\,c_o^{1/4}\mu^{1/2}},
\label{eq:Wexp}
\end{equation}
where $W=V-(s^2-1)/(4x^2)$. For $\ell=2$ this is proportional to $19/3$ for the scalar and to $5$ for the axial field. It agrees with the numerical potentials to better than $10^{-6}$.

To build in the admissible branch at $x=0$, we evolve $\varphi\equiv x^{-(s+1)/2}\psi$, which obeys
\begin{equation}
\partial_t^2\varphi=\partial_x^2\varphi+\frac{s+1}{x}\partial_x\varphi-W\varphi,\qquad W\equiv V-\frac{s^2-1}{4x^2}.
\label{eq:regularized}
\end{equation}
This is a radial wave equation in $s+2$ dimensions, and $W=O(x^{-3/2})$ [Eq.~(\ref{eq:Wexp})] is integrable with respect to its measure $x^{s+1}dx$. Near the core $\varphi\simeq1+w_0x^{1/2}/(s/2+1/4)$, with $w_0$ the coefficient in Eq.~(\ref{eq:Wexp}), so $\partial_x\varphi$ diverges as $x^{-1/2}$. The regularity condition is therefore that the flux $x^{s+1}\partial_x\varphi$ vanish at $x=0$. We discretize $x$ on a staggered grid $x_i=(i+1/2)h$, for which the flux through the face at $x=0$ is identically zero, and integrate in time with second-order leapfrog at Courant factor $0.5$. Because the scalar is evolved with $s=0$, regularity of $\varphi$ selects the Friedrichs extension. The background $r(x)$ is obtained by inverting Eq.~(\ref{eq:xinterior}) in the core, a high-accuracy quadrature of $dr_*/dr$ in the shell, and the standard exterior relation, followed by Newton refinement. The outer boundary at $x=700M$ is causally disconnected from the extraction point during the run. Schwarzschild reference evolutions use the same scheme on $r_*\in[-400M,700M]$.

Initial data are a time-symmetric Gaussian in $\psi$, proportional to $\exp[-(r_*-40M)^2/(8M^2)]$, with the observer at $r_*=120M$. The compact-support data are the same Gaussian multiplied by $\exp[1-1/(1-z^2)]$ with $z=(r_*-40M)/(8M)$, and vanish for $|z|\ge1$. Pulse and observer are placed at the same areal radii as in the BH runs. We use $h=0.02M$, $0.01M$, and $0.005M$; the figures show the last. Over $100M<t<400M$ the observed convergence order of $\psi$ is $2.0$ for the BH and for the axial field in all models, and $2.00$, $1.93$, $1.85$ and $1.81$ for the scalar field with $C=0.9\,C_{\rm crit}$ and $M=0.2$, $0.3$, $0.4$ and $0.5$, respectively. For the other members of the fixed-mass sequence the scalar order is $1.92$--$1.93$. The $O(x^{-3/2})$ singular part of $W$ near the core can reduce the scalar order below two. The difference between the two highest resolutions is at most $4\times10^{-5}$, for signals of order $0.3$. The tails are computed with $h=0.04M$ in extended precision. The fits of Sec.~\ref{sec:results} are linear least-squares fits for the amplitudes and tail coefficients, nested in a nonlinear minimization over the complex fundamental frequency. The waveform is sampled every $0.04M$, and the residuals are weighted by $\exp(0.2\,T/M)$, with $T=\min(t-185M,30M)$, to compensate for the decay of the signal. In addition to the variations given there, using $h=0.01M$ instead of $0.005M$ changes the fitted frequencies by at most $3\times10^{-6}$, and including one or three fixed overtones instead of two by at most $1.2\times10^{-5}$ and $4\times10^{-6}$, respectively. All these numbers are maxima over the seven models and the two fields; the largest changes under variations of the interval and of the tail series occur for the axial field of the $M=0.5$ model. As a check of the fitting procedure, with the same tail powers, applied from $t=180M$ to $260M$ to the BH waveforms it gives $M\omega=0.3737-0.0890i$ (axial, $\ell=2$) and $0.4836-0.0968i$ (scalar, $\ell=2$), the known fundamental QNMs~\cite{Berti2009}.

The radial eigenvalues are obtained from a finite-volume discretization of the radial pulsation equation of Paper I. At the $C_{\rm crit}$ given by the turning-point criterion, $|M^2\omega_0^2|<10^{-7}$ for all four masses.

The QNM frequencies are computed as follows. The background is integrated with an eighth-order adaptive Runge--Kutta method with relative tolerance $10^{-13}$. The admissible solution is started from its Frobenius series at a radius $r_0$ and integrated to $R$ with fourth-order Runge--Kutta steps uniform in $\ln r$, using $N$ steps in the core and $N$ in the shell. The series is truncated when its terms fall below $10^{-17}$ of the sum, which requires $39$--$60$ terms. The outgoing solution is written as $e^{i\omega r_*}g(r)$, and $g$ is started from its asymptotic series in $1/r$ at $r=R+D\,e^{i\theta}$ with $\theta=\pi/2-\arg\omega$, for which $e^{i\omega r}$ decays fastest along the ray. This series is truncated when two consecutive terms fall below $10^{-18}$, or at its smallest terms, which requires $10$--$17$ terms. It is integrated to $R$ with $6000$ fourth-order Runge--Kutta steps uniform in $\ln(1+|r-R|/M)$. The Wronskian is evaluated at $r=R$, and the secant iteration stops when $M\omega$ changes by less than $10^{-12}$. For Table~\ref{tab:qnm} and Fig.~\ref{fig:spectrum} we use $N=8000$, $r_0=\min(R_o,0.8\mu)$, and $D=60M$ for $|M\omega|<5$. Halving $N$ changes these frequencies by less than $10^{-8}$.

For Fig.~\ref{fig:phase} we use $N=20000$ and $D=300/|\omega|$ for $|M\omega|\ge5$, and start the inner series at $\omega x(r_0)\simeq2$ for the highest frequency. The inner and outer series then require up to $55$ and $13$ terms, respectively. Tracking the modes downward from $M\operatorname{Re}\omega\simeq110$ identifies the families. At such high frequencies the surface reflection is very weak (of order $10^{-9}$ for the $M=0.3$ model near $M\operatorname{Re}\omega=110$), making the frequency offsets sensitive to numerical integration and matching errors. A small numerical Wronskian is therefore not sufficient evidence of convergence. We tested the highest-frequency mode of each of the eight families ($\ell=2$ and $3$, scalar and axial, $M=0.3$ and $0.5$) by varying each setting separately (Table~\ref{tab:hiconv}). The number of steps $N$ is the only significant source of error. The changes decrease as $N^{-4}$, and extrapolation gives errors at $N=20000$ of $9\times10^{-6}$ in $\delta$ and $6\times10^{-7}$ in $M\operatorname{Im}\omega$. For comparison, $\delta$ is between $0.04$ and $0.28$ for these modes, and $|M\operatorname{Im}(\omega-\omega_L)|$ is between $10^{-4}$ and $6\times10^{-4}$.

As an independent test, we recomputed the same eight modes with a separate code in quadruple precision. It integrates the outgoing solution inward from $R$ through the shell and the core, together with the TOV equations rather than on an interpolated background, and matches it to the inner series at $r_0$ instead of at $R$. The truncation criteria of the series are $10^{-32}$. With the same number of steps, the two codes agree to better than $10^{-7}$ in $\delta$ and $M\operatorname{Im}\omega$, which shows that roundoff, the interpolation of the background and the choice of matching point are unimportant at this level. The quadruple-precision results converge at fourth order between $5000$, $10000$ and $20000$ steps, to the same limit as the double-precision ones.

\begin{table}[htbp]
\caption{Changes in $\delta$ and $M\operatorname{Im}\omega$ of the highest-frequency modes ($M\operatorname{Re}\omega\simeq110$) when each numerical setting is varied from its reference value: $N=20000$, $6000$ exterior steps, $D=300/|\omega|$, $\theta=\pi/2-\arg\omega$, $\omega x(r_0)\simeq2$, and background tolerance $10^{-13}$. The entries are maxima over the eight mode families.}
\label{tab:hiconv}
\begin{ruledtabular}
\begin{tabular}{lcc}
Variation & $|\Delta\delta|$ & $|\Delta(M\operatorname{Im}\omega)|$\\
\colrule
$N=10000$ & $1.3\times10^{-4}$ & $9\times10^{-6}$\\
$N=40000$ & $8\times10^{-6}$ & $6\times10^{-7}$\\
Exterior steps $3000$, $12000$ & $<10^{-7}$ & $<10^{-7}$\\
$D=150/|\omega|$, $600/|\omega|$ & $<10^{-7}$ & $<10^{-7}$\\
$\theta$ changed by $\pm0.2$ & $<10^{-7}$ & $<10^{-7}$\\
$\omega x(r_0)\simeq1$, $4$ & $5\times10^{-7}$ & $<10^{-7}$\\
Background tolerance $10^{-11}$ & $<10^{-7}$ & $<10^{-7}$\\
Quadruple precision, $N=20000$ & $<10^{-7}$ & $<10^{-7}$\\
\end{tabular}
\end{ruledtabular}
\end{table}



%
\end{document}